\documentclass[%
 preprint, 
 amsmath,amssymb,
 aps, physrev,
]{revtex4-2}

\usepackage{graphicx}
\usepackage{dcolumn}
\usepackage{bm}

\begin{document}
\title{A Two-parameter Mean Velocity Profile in Stably Stratified Atmospheric Boundary Layers Based on Lie Group Analysis}
\author{Xin Shao}
\altaffiliation[Present address: ]{Department of Earth and Environment, Boston University, Boston, MA 02215, USA.}
\affiliation{State Key Laboratory of Severe Weather Meteorological Science and Technology, Nanjing University, Nanjing, 210023, China}
\affiliation{Key Laboratory of Urban Meteorology, China Meteorological Administration, Beijing, 100089, China}
\affiliation{School of Atmospheric Sciences, Nanjing University, Nanjing, 210023, China}
\author{Ning Zhang}
\email{ningzhang@nju.edu.cn}
\affiliation{State Key Laboratory of Severe Weather Meteorological Science and Technology, Nanjing University, Nanjing, 210023, China}
\affiliation{Key Laboratory of Urban Meteorology, China Meteorological Administration, Beijing, 100089, China}
\affiliation{School of Atmospheric Sciences, Nanjing University, Nanjing, 210023, China}
\author{Jianning Sun}
\affiliation{School of Atmospheric Sciences, Nanjing University, Nanjing, 210023, China}
\affiliation{Joint International Research Laboratory of Atmospheric and Earth System Sciences, Nanjing University, Nanjing, 210023, China}
\author{Chaoxun Hang}
\affiliation{School of Oceanography, Shanghai Jiao Tong University, Shanghai, 200030, China}
\author{Changwei Liu}
\affiliation{School of Atmospheric Sciences, Sun Yat-sen University, and Southern Marine Science and Engineering Guangdong Laboratory (Zhuhai), Zhuhai, China}

\date{\today}

\begin{abstract}
Monin--Obukhov similarity theory (MOST) is the cornerstone of turbulent exchange parameterizations in weather, climate, and wind energy models, yet it fails beyond weakly stable stratification, a limitation that has persisted since its formulation seven decades ago. Using Lie group analysis, we analytically derive scaling laws in which the mixing length is proportional to a power of the Ozmidov scale, with the exponent changing from 4/7 at moderate stability to 4/5 at strong stability, corresponding to a loss of vertical coupling between turbulent eddies. These laws yield a mean velocity profile model that depends on two parameters, the stability parameter and the gradient Richardson number, with no coefficients fitted to observations. Seven field datasets over diverse surfaces support both the scaling laws and the model, which reduces the root-mean-square error by about half relative to the classical linear form of MOST. These results provide a new theoretical perspective for understanding stably stratified turbulence.
\end{abstract}
\maketitle  

\section{\label{sec:level1}Introduction}
Stably stratified wall-bounded turbulence is common in the atmosphere, occurring over land at night, over polar ice sheets, and over cold water \cite{Mahrt2014,Stull1988,Wyngaard2010}. Understanding it is important for predicting pollutant dispersion, fog and frost formation, and wind farm efficiency \cite{Ding2016,Li2022,Ren2022,Shen2025,Stjern2023}. The structure of stably stratified turbulence is set by the competition between shear production of turbulence and buoyant destruction. Stable stratification suppresses the vertical motions of turbulence, and as a consequence, the mean velocity profile in stable boundary layers deviates from the logarithmic law of the wall that holds for neutrally stratified boundary layers \cite{Prandtl1925,VonKarman1930}. Monin--Obukhov similarity theory (MOST) \cite{Monin1954}, one of the most influential theories in the atmospheric boundary layer, is widely used to describe this deviation and has become the cornerstone of turbulence parameterization in air quality, weather, climate, and wind energy models \cite{Bougeault1989,Bretherton2009,Calaf2022,Foken2006,Li2020,Nakanishi2006,Nieuwstadt1984,Pleim2007,Sandu2013}. MOST formulates the non-dimensional mean velocity shear as a function of the stability parameter $\zeta$:
\begin{equation}\label{eq:1}
\frac{\kappa z}{{u}_{*}}S={\phi }_{m}\left( \zeta \right),
\end{equation}
where $\kappa =0.4$ is the Karman constant, $z$ denotes the height above the ground, $S=\partial U/\partial z$ denotes the mean velocity shear with $U$ being the mean velocity, ${u}_{*}$ is the friction velocity, and $\zeta =z/L$ with $L$ being the Obukhov length. Under stable conditions, the simplest choice, following \citet{Monin1954}, is to retain the first-order term of the power-series expansion of ${\phi }_{m}$ in $\zeta$ \citep{Businger1971,Dyer1974,Hogstrom1988}:
\begin{equation}\label{eq:2}
{\phi }_{m}=1+\beta \zeta ,
\end{equation}
where $\beta =6$ is an empirical coefficient \cite{Hogstrom1988}. However, the first-order expansion implies that Eq. \eqref{eq:2} is valid only under weakly stable conditions ($0\leq \zeta \lesssim O(1/\beta )$) and fails under moderately and strongly stable conditions ($\zeta \gtrsim O(1/\beta )$), as documented in many studies \cite{Grachev2013,Hong2010,Mahrt2007,Shao2023,Shao2024}. Despite seven decades of research, the complexity of stably stratified turbulence has prevented a unified theory spanning these stability regimes \cite{Derbyshire1990,Katul2014,Mahrt2014}.

Lots of efforts have been devoted to identifying the key factors controlling the mean velocity profile \cite{Cheng2020,Cheng2023,Gioia2010,Grachev2015,Katul2011,Li2016,Salesky2013,Sorbjan2006,Sorbjan2007,Sorbjan2010,Zilitinkevich2007,Zilitinkevich2013}. 
\citet{Katul2011} and \citet{Salesky2013} derived ${\phi }_{m}\left( \zeta \right)$ by assuming that the size of the momentum-transporting eddies scales with $z$, the latter with a correction for buoyancy. As stable stratification strengthens, however, buoyancy limits the vertical extent of the eddies, and the momentum-transporting eddy size no longer scales with $z$ \citep{Nieuwstadt1984,Pahlow2001}. The Ozmidov scale ${L}_{\mathrm{oz}}={\left( \varepsilon /{N}^{3}\right)}^{1/2}$, which represents the largest isotropic scale in stably stratified flows \citep{Dougherty1961,Ozmidov1965}, is then expected to become a more relevant length scale, where $\varepsilon $ is the dissipation rate of turbulence kinetic energy (TKE) and $N$ is the buoyancy frequency. \citet{Li2016} introduced ${L}_{\mathrm{oz}}$ into the phenomenological model of \citet{Katul2011} as a constraint for momentum-transporting eddy size. However, the relationship between the Ozmidov scale and the eddy size is assumed rather than derived from the governing equations. More recently, Shao et al. \cite{Shao2024} showed that the Ozmidov scale does not by itself set the size of the dominant momentum-transporting eddies. Furthermore, these studies focused on moderately stable conditions ($O(1/\beta )\lesssim \zeta \lesssim O(1)$), where turbulent eddies are vertically coupled across layers \cite{Lan2018,Lan2019}, leaving the role of the Ozmidov scale under strongly stable conditions ($\zeta \gtrsim O(1)$) unexplored. Under strongly stable conditions, turbulent eddies are sliced into thin pancake layers and are vertically decoupled across layers \cite{Shao2023}. This change in turbulence structure suggests that the relationship between the momentum transporting eddies and the Ozmidov scale differs between stability regimes.

To address these gaps, we use Lie group analysis \cite{Cantwell2002,Oberlack2001,She2017,Tong2024} to analytically derive scaling laws relating the mixing length, a measure of the size of the momentum-transporting eddies, to the Ozmidov scale. From these scaling laws, we develop a mean velocity profile model that extends from the weakly stable regime, where Eq.~\eqref{eq:2} applies, to the moderately and strongly stable regimes. We show that under moderately and strongly stable conditions, $\phi_m$ depends not only on $\zeta$ but also on the gradient Richardson number $\mathrm{Ri}_{g}={N}^{2}/{S}^{2}$. A recent generalization of MOST also introduces an additional parameter, the flow anisotropy \cite{Stiperski2023}. Unlike the anisotropy, an internal property of the turbulence, $\mathrm{Ri}_{g}$ is a property of the mean flow. Note that, although Lie group analysis has previously been applied to stable boundary layers \cite{Ji2023,Yano2024}, these studies only focus on the weakly stable conditions. The derived scaling laws and model are validated against seven observational datasets, including CASES-99 (the Cooperative Atmosphere-Surface Exchange Study in October 1999) \cite{Poulos2002}, the Idaho experiment \cite{Gao2024}, the NEAR and RIM towers from METCRAX-II (the second Meteor Crater Experiment) \cite{Jeglum2016}, the Changdao experiment, MOSAiC (the Multidisciplinary drifting Observatory for the Study of Arctic Climate) \cite{Liu2023}, and the Dayangshan experiment. These datasets cover flat grassland, semi-arid sagebrush steppe, a crater basin, gently sloping island terrain, Arctic sea ice, and coastal bare ground. Details of the data and data processing are described in Text S1 in the supplemental material \cite{SupplementalMaterial}.

\section{\label{sec:level2}Lie group analysis}
Lie group theory provides a systematic mathematical framework for identifying symmetries, i.e., continuous transformations under which differential equations remain invariant \cite{Cantwell2002,Frisch1995,Hassani2013}, and these invariant transformations can reveal conservation laws and scaling relations. This study employs Lie group theory to identify symmetries embedded in the governing equations of stable atmospheric boundary layers. Under stationary and horizontally homogeneous conditions, the momentum, heat, and TKE budget equations are expressed as \cite{Stull1988,Zilitinkevich2007}:
\begin{equation}\label{eq:3}
0=-{P}_{x}+\frac{\partial }{\partial z}\left( -\overline{{u}^{'}{w}^{'}}\right) ,
\end{equation}
\begin{equation}\label{eq:4}
0=\frac{\partial }{\partial z}\left( -\overline{{w}^{'}\theta '}\right) +J,
\end{equation}
\begin{equation}\label{eq:5}
0={u}_{*}^{2}S+\frac{g}{\overline{\theta }}\overline{{w}^{'}\theta '}-{T}_{\mathrm{uvwp}}-\varepsilon,
\end{equation}
where $x$, $y$, and $z$ denote the streamwise, spanwise, and vertical directions, $u$, $v$, and $w$ are the corresponding velocity components, the overbars denote the Reynolds averaging, the primes denote the fluctuations from the averages, ${P}_{x}$ denotes the streamwise mean pressure gradient, $\theta$ denotes the potential temperature, $J$ denotes the radiative heating/cooling rate, and ${T}_{\mathrm{uvwp}}=\partial \left( 0.5\overline{{w}^{'}\left( {u}^{'2}+{v}^{'2}+{w}^{'2}\right) }+\overline{w'p'}\right) /\partial z$ with $p$ being the pressure (the density is absorbed into $p$). The terms on the right-hand side of Eq.~\eqref{eq:5} are, from left to right, shear production, buoyancy, transport of turbulence and pressure, and dissipation, respectively. Note that ${T}_{\mathrm{uvwp}}$ is often assumed negligible in earlier work \cite{Katul2011,Li2016,Salesky2013} but may become significant under strongly stable conditions and hence it is retained here. The lower boundary conditions at the ground are $U=0$ and $\overline{\theta}=\theta_s$, and because the surface potential temperature $\theta_s$ evolves much more slowly than the turbulence, we treat $\theta_s$ as constant. Based on how the turbulence structure changes with increasing stability, the three regimes are defined as follows: weakly stable (${L}_{\mathrm{oz}}/z>1$, ${\mathrm{Ri}}_{g}<0.25$), where eddies scale with $z$ \citep{Li2016}; moderately stable (${L}_{\mathrm{oz}}/z\leq 1$, ${\mathrm{Ri}}_{g}<0.25$), where eddy size no longer scales with $z$; and strongly stable (${\mathrm{Ri}}_{g}\geq 0.25$), where thin pancake layers develop \cite{Shao2023}.

To explicitly incorporate the momentum-transport-related length scale and the Ozmidov scale into the governing equations, we replace the momentum flux $-\overline{u'w'}={u}_{*}^{2}$, where ${u}_{*}$ is the local friction velocity, in Eq.~\eqref{eq:3} with ${L}_{m}^{2}{S}^{2}$, where ${L}_{m}={u}_{*}/S$ is the mixing length, and the dissipation rate $\varepsilon $ in Eq.~\eqref{eq:5} with ${L}_{\mathrm{oz}}^{2}{N}^{3},$ where ${N}^{2}=\frac{g}{\overline{\theta }}\frac{\partial \overline{\theta }}{\partial z}.$ Eqs.~\eqref{eq:3}--\eqref{eq:5} can then be rewritten as
\begin{equation}\label{eq:6}
0=-{P}_{x}+\frac{\partial }{\partial z}\left( {L}_{m}^{2}{S}^{2}\right),
\end{equation}
\begin{equation}\label{eq:7}
0=\frac{\partial }{\partial z}\left( -\overline{{w}^{'}\theta '}\right) +J,
\end{equation}
\begin{equation}\label{eq:8}
0={L}_{m}^{2}{S}^{3}+\frac{g}{\overline{\theta }}\overline{{w}^{'}\theta '}-{T}_{\mathrm{uvwp}}-{L}_{\mathrm{oz}}^{2}{N}^{3}.
\end{equation}
Lie group analysis shows that the dilation transformations constitute a symmetry group of Eqs.~\eqref{eq:6}--\eqref{eq:8}, which are expressed as (see Text S2 in the supplemental material \cite{SupplementalMaterial}):
\begin{equation}\label{eq:9}
\begin{aligned}
 &\widetilde P_x=e^{a_P}P_x,\widetilde{\partial z}=e^{a_z}\partial z,
 \widetilde L_m=e^{a_m}L_m,\widetilde S=e^{a_S}S,
 \widetilde{\overline\theta}=e^{a_\theta}\overline\theta,\\
&\widetilde{\overline{w'\theta'}}=e^{a_{w\theta}}\overline{w'\theta'},
 \widetilde L_{\mathrm{oz}}=e^{a_{\mathrm{oz}}}L_{\mathrm{oz}},
 \widetilde T_{\mathrm{uvwp}}=e^{a_T}T_{\mathrm{uvwp}},
 \end{aligned}
\end{equation}
where ${a}_{P}$, ${a}_{z}$, ${a}_{m}$, ${a}_{S}$, ${a}_{\theta }$, ${a}_{w\theta }$, ${a}_{\mathrm{oz}}$, and ${a}_{T}$ are group parameters and the tilde indicates the transformed variables. Because Eqs.~\eqref{eq:6}--\eqref{eq:8} involve only vertical derivatives, the dilation acts on the vertical separation $\partial z=z-{z}_{\mathrm{ref}}$ rather than on the height itself, through a coordinate dilation centered at a reference height ${z}_{\mathrm{ref}}$. The radiative heating/cooling rate $J$  acts as a background forcing and does not dilate with the flow variables. The characteristic equations of the group are expressed as
\begin{equation}\label{eq:10}
\begin{aligned}
\frac{\mathrm{d}P_x}{a_PP_x}
=\frac{\mathrm{d}(\partial z)}{a_z\partial z}
=\frac{\mathrm{d}L_m}{a_mL_m}
=\frac{\mathrm{d}S}{a_SS}
=\frac{\mathrm{d}\overline{\theta}}{a_\theta\overline{\theta}}
=\frac{\mathrm{d}\overline{w'\theta'}}{a_{w\theta}\overline{w'\theta'}}
=\frac{\mathrm{d}L_{\mathrm{oz}}}{a_{\mathrm{oz}}L_{\mathrm{oz}}}
=\frac{\mathrm{d}T_{\mathrm{uvwp}}}{a_TT_{\mathrm{uvwp}}}.
 \end{aligned}
\end{equation}
In the TKE budget, Eq.~\eqref{eq:8}, shear production and dissipation form the leading-order balance, while buoyancy and transport are first-order corrections because their magnitudes are small compared with shear production \citep{Katul2011,Katul2014,Li2016,Zilitinkevich2007}. We first show that, on this basis, the Lie group analysis recovers Eq.~\eqref{eq:2}. Under weakly stable conditions, we consider the deviation of ${L}_{m}$ from its neutral form ${L}_{m}=\kappa z$ associated with variations in $\zeta $, which arise from the first-order variation of buoyancy. The dilation is therefore applied to first-order variations, rather than to the leading-order balance. Since $\zeta =-\kappa z\frac{g}{\overline{\theta }}\overline{{w}^{'}\theta '}/({L}_{m}^{3}{S}^{3})$ and hence the buoyancy term $g\overline{{w}^{'}{\theta }^{'}}/\overline{\theta }=-\zeta {L}_{m}^{3}{S}^{3}/(\kappa z)$, requiring the first-order variation of the buoyancy term, $\partial (\zeta {L}_{m}^{3}{S}^{3}/(\kappa z))$, to dilate in the same way as that of the shear production term $\partial ({L}_{m}^{2}{S}^{3})$ yields $\widetilde{\partial \zeta }=\exp  \left( {a}_{z}-{a}_{m}\right) \partial \zeta$. Note that $z$ transforms in the same way as $\partial z$ (i.e., ${z}_{\mathrm{ref}}=0$) because turbulent eddies scale with $z$ in this regime. Since $\partial (\kappa z/{L}_{m})$ transforms as $\widetilde{\partial (\kappa z/{L}_{m})}=\exp  \left( {a}_{z}-{a}_{m}\right) \partial (\kappa z/{L}_{m})$, we have $\widetilde{\frac{\partial \left( \kappa z/{L}_{m}\right) }{\partial \zeta }}=\frac{\partial \left( \kappa z/{L}_{m}\right) }{\partial \zeta }$. Therefore, treating $\frac{\partial \left( \kappa z/{L}_{m}\right) }{\partial \zeta }$  as a constant $\beta$ yields
\begin{equation}\label{eq:11}
\frac{{L}_{m}}{\kappa z}=\frac{1}{1+\beta \zeta }.
\end{equation}
This equation is mathematically equivalent to Eq.~\eqref{eq:2} given ${\phi }_{m}=\kappa z/{L}_{m}$.

Under moderately and strongly stable conditions, invariance of Eqs.~\eqref{eq:6} and \eqref{eq:7} under the dilation transformations leads to
\begin{equation}\label{eq:12}
{a}_{P}=2{a}_{m}+2{a}_{S}-{a}_{z},
\end{equation}
\begin{equation}\label{eq:13}
0={a}_{w\theta }-{a}_{z}.
\end{equation}
For Eq.~\eqref{eq:8}, we require the transformation to preserve the leading-order balance between shear production and dissipation, which gives
\begin{equation}\label{eq:14}
2{a}_{m}+3{a}_{S}=2{a}_{\mathrm{oz}}-\frac{3}{2}{a}_{z}.
\end{equation}
Here the buoyancy and transport terms are not required to dilate in the same way as shear production \cite{Katul2011,Katul2014,Li2016,Zilitinkevich2007}. Imposing exact dilation constraints on these small terms may exclude approximate scaling symmetries relevant to the dominant dynamics \cite{Fushchich1989,Grebenev2007}, which may prevent the resulting scaling laws from capturing the observed variation of the flow variables. For example, since the flux Richardson number ${\mathrm{Ri}}_{f}=-\frac{g}{\overline{\theta }}\overline{{w}^{'}\theta '}/({L}_{m}^{2}{S}^{3})$, requiring the buoyancy term to scale identically to the shear production term would make $\widetilde{{\mathrm{Ri}}_{f}}={\mathrm{Ri}}_{f}$, whereas ${\mathrm{Ri}}_{f}$ increases with stability under moderately stable conditions \cite{Katul2014,Zilitinkevich2013}. At this stage, Eq.~\eqref{eq:14} constrains only the leading-order terms, with the first-order contributions retained explicitly in the subsequent analysis where needed. At the scale of the dominant eddies, the same leading-order balance also implies an additional constraint.
Since ${L}_{m}$ is no longer constrained by the surface under moderately and strongly stable conditions \cite{Li2016,Nieuwstadt1984,Pahlow2001,Shao2024,Wyngaard1972,Wyngaard1973,Wyngaard2010}, we consider local eddies whose vertical extent is controlled by the thermal layer thickness ${h}_{\theta }$, which sets the characteristic scale of the local vertical separations $\partial z=z-z_{\mathrm{ref}}$. The mean velocity difference $\delta U$ across the layer characterizes the energy containing motions. Within this layer, the shear production and dissipation scale as ${u}_{*}^{2}\delta U/{h}_{\theta }$ and ${\left( \delta U\right) }^{3}/{h}_{\theta }$ \cite{Tong2024}, respectively. Shear production and dissipation are of the same leading order in the TKE budget, giving $\delta U\sim {u}_{*}$. Consequently, ${L}_{m}={u}_{*}/S\sim {u}_{*}{h}_{\theta }/\delta U\sim {h}_{\theta }$. Since ${h}_{\theta }$ is a vertical separation and therefore transforms with exponent ${a}_{z}$, it follows that
\begin{equation}\label{eq:15}
{a}_{m}={a}_{z}.
\end{equation}
The boundary condition $U=0$ is automatically preserved under dilation and imposes no additional constraint. In contrast, preserving $\overline{\theta}=\theta_s$ at the lower boundary requires $\exp(a_\theta)\theta_s=\theta_s$, yielding
\begin{equation}\label{eq:16}
{a}_{\theta }=0.
\end{equation}
Eqs.~\eqref{eq:12}--\eqref{eq:16} leave the dilation parameters underdetermined and require one additional constraint.

Under moderately stable conditions, vertically coupled eddies transport momentum and heat with similar efficiencies \cite{Lan2018,Lan2019}. Previous studies showed that the turbulent Prandtl number ${\mathrm{Pr}}_{t}=\mathrm{Ri}_{g}/\mathrm{Ri}_{f}=-{N}^{2}{L}_{m}^{2}\overline{\theta }S/(g\overline{{w}^{'}\theta '})$, which measures the relative efficiencies of momentum and heat exchange, is insensitive to stability in this regime \cite{Katul2014,Zilitinkevich2013}, a behavior known as the Reynolds analogy. Although Venayagamoorthy and Stretch \cite{Venayagamoorthy2010} argued that ${\mathrm{Pr}}_{t}$ increases linearly with ${\mathrm{Ri}}_{g}$, the difference between their formulation and the neutral value of ${\mathrm{Pr}}_{t}$ is small and lies within the scatter of experimental and numerical results \cite{Li2019}. Using Eq.~\eqref{eq:9}, one can derive that $\widetilde{{\mathrm{Pr}}_{t}}=\exp \left( 2{a}_{m}+{a}_{S}-{a}_{w\theta }+{a}_{\theta }-{a}_{z}\right) {\mathrm{Pr}}_{t}$ and $\widetilde{\mathrm{Ri}_{g}}=\exp  \left( -{a}_{z}-2{a}_{S}\right) \mathrm{Ri}_{g}$, and hence the Reynolds analogy gives $2{a}_{m}+{a}_{S}-{a}_{w\theta }+{a}_{\theta }-{a}_{z}={\epsilon }_{1}\left( -{a}_{z}-2{a}_{S}\right)$, where ${\epsilon }_{1}$ is a small parameter. Combining this constraint with Eqs.~\eqref{eq:12}--\eqref{eq:16} yields, to leading order in ${\epsilon }_{1}$, ${a}_{\mathrm{oz}}=7{a}_{m}/4$. Accordingly, the third and seventh terms in Eq.~\eqref{eq:10} reduce to
\begin{equation}\label{eq:17}
\begin{aligned}
 \frac{\mathrm dL_m}{a_mL_m}
 =\frac{\mathrm dL_{\mathrm{oz}}}{(7a_m/4)L_{\mathrm{oz}}}.
 \end{aligned}
\end{equation}
Solving Eq.~\eqref{eq:17} yields ${L}_{m}\sim {L}_{\mathrm{oz}}^{4/7}$. Since $z$ is not dilated under moderately and strongly stable conditions and is the only length in Eqs.~\eqref{eq:6}--\eqref{eq:8} that is invariant under the dilation transformations, it provides the natural normalization for the relation ${L}_{m}\sim {L}_{\mathrm{oz}}^{4/7}$, which leads to
\begin{equation}\label{eq:18}
\frac{{L}_{m}}{z}={I}_{1}{\left( \frac{{L}_{\mathrm{oz}}}{z}\right) }^{4/7 },
\end{equation}
where ${I}_{1}$ is a coefficient invariant under the dilation transformations. Here, $z$ reflects the height-dependent mean shear and stratification in which the local eddies form, rather than a geometric constraint imposed by the surface.

Under strongly stable conditions, thin pancake layers are associated with stronger suppression of heat transport than of momentum transport \cite{Lan2018,Shao2023}. The Reynolds analogy therefore no longer holds, and the increase in $\mathrm{Ri}_{f}$ is negligible compared to that of $\mathrm{Ri}_{g}$ as stratification intensifies, as supported by numerous datasets from field observations, laboratory experiments, and numerical simulations \cite{Li2019,Katul2014,Zilitinkevich2007}. Under dilation transformations given by Eq.~\eqref{eq:9}, $\mathrm{Ri}_{f}$ transforms as $\widetilde{\mathrm{Ri}_{f}}=\exp  \left( {a}_{w\theta }-{a}_{\theta }-2{a}_{m}-3{a}_{S}\right) \mathrm{Ri}_{f}$. The relatively weak variation of $\mathrm{Ri}_{f}$ compared to $\mathrm{Ri}_{g}$ provides the additional constraint: ${a}_{w\theta }-{a}_{\theta }-2{a}_{m}-3{a}_{S}={\epsilon }_{2}\left( -{a}_{z}-2{a}_{S}\right)$, where ${\epsilon }_{2}$ is a small parameter. Combining this constraint with Eqs.~\eqref{eq:12}--\eqref{eq:16} yields, to leading order in ${\epsilon }_{2}$, ${a}_{\mathrm{oz}}=5{a}_{m}/4$. Accordingly, the third and seventh terms in Eq.~\eqref{eq:10} reduce to
\begin{equation}\label{eq:19}
\begin{aligned}
 \frac{\mathrm dL_m}{a_mL_m}
 =\frac{\mathrm dL_{\mathrm{oz}}}{(5a_m/4)L_{\mathrm{oz}}}.
 \end{aligned}
\end{equation}
Solving Eq.~\eqref{eq:19} yields ${L}_{m}\sim {L}_{\mathrm{oz}}^{4/5}$. 
We again use $z$ to normalize the relation, yielding
\begin{equation}\label{eq:20}
\frac{{L}_{m}}{z}={I}_{2}{\left( \frac{{L}_{\mathrm{oz}}}{z}\right) }^{4/5 },
\end{equation}
where ${I}_{2}$ is a coefficient invariant under the dilation transformations.

The coefficients ${I}_{1}$ and ${I}_{2}$ can be determined from continuity conditions of the relation between ${L}_{m}$ and ${L}_{\mathrm{oz}}$. Because the transition from weak to moderate stability is formulated in terms of ${L}_{\mathrm{oz}}$, we rewrite Eq.~\eqref{eq:2} as a relation between ${L}_{m}$ and ${L}_{\mathrm{oz}}$  (Text S3 in the supplemental material \cite{SupplementalMaterial}).
At this transition  (${L}_{\mathrm{oz}}/z=1$), Eq. \eqref{eq:2} predicts ${L}_{m}/z=0.18$ and Eq.~\eqref{eq:18} predicts ${L}_{m}/z={I}_{1}$, yielding ${I}_{1}=0.18$. Similarly, at the transition from moderate to strong stability ($\mathrm{Ri}_{g}=0.25$), Eq.~\eqref{eq:18} predicts ${L}_{m}/z={I}_{1}{\left( {L}_{\mathrm{oz}}/z\right) }_{c}^{4/7}$ and Eq.~\eqref{eq:20} predicts ${L}_{m}/z={I}_{2}{\left( {L}_{\mathrm{oz}}/z\right) }_{c}^{4/5}$, where ${\left( {L}_{\mathrm{oz}}/z\right) }_{c}$ denotes the critical value of ${L}_{\mathrm{oz}}/z$ at the transition. It follows that ${I}_{2}={I}_{1}{\left( {L}_{\mathrm{oz}}/z\right) }_{c}^{-8/35}$. Using Eq.~\eqref{eq:8} and neglecting ${T}_{\mathrm{uvwp}}$, ${L}_{\mathrm{oz}}/z$ can be rewritten as ${L}_{\mathrm{oz}}/z={L}_{m}/z{\left( 1-\mathrm{Ri}_{f}\right) }^{1/2}\mathrm{Ri}_{g}^{-3/4}$. Substituting Eq.~\eqref{eq:18} into this relation yields ${\left( {L}_{\mathrm{oz}}/z\right) }_{c}={\left( {I}_{1}{\left( 1-\mathrm{Ri}_{fc}\right) }^{1/2}\mathrm{Ri}_{gc}^{-3/4}\right) }^{7/3}$, where $\mathrm{Ri}_{fc}$ is the critical value of $\mathrm{Ri}_{f}$ at the transition and $\mathrm{Ri}_{gc}=0.25$. Previous studies suggest that $\mathrm{Ri}_{fc}=\mathrm{Ri}_{gc}=0.25$ \cite{Katul2014,Zilitinkevich2007}, which leads to ${I}_{2}=0.28$. Although $\mathrm{Ri}_{fc}$ and $\mathrm{Ri}_{gc}$ may vary within the range of 0.2-0.25 \cite{Grachev2013,Shao2023}, the resulting variation in the estimated ${I}_{2}$ is less than 10\%.

\begin{figure}[t]
\centering
\includegraphics[width=0.7\columnwidth]{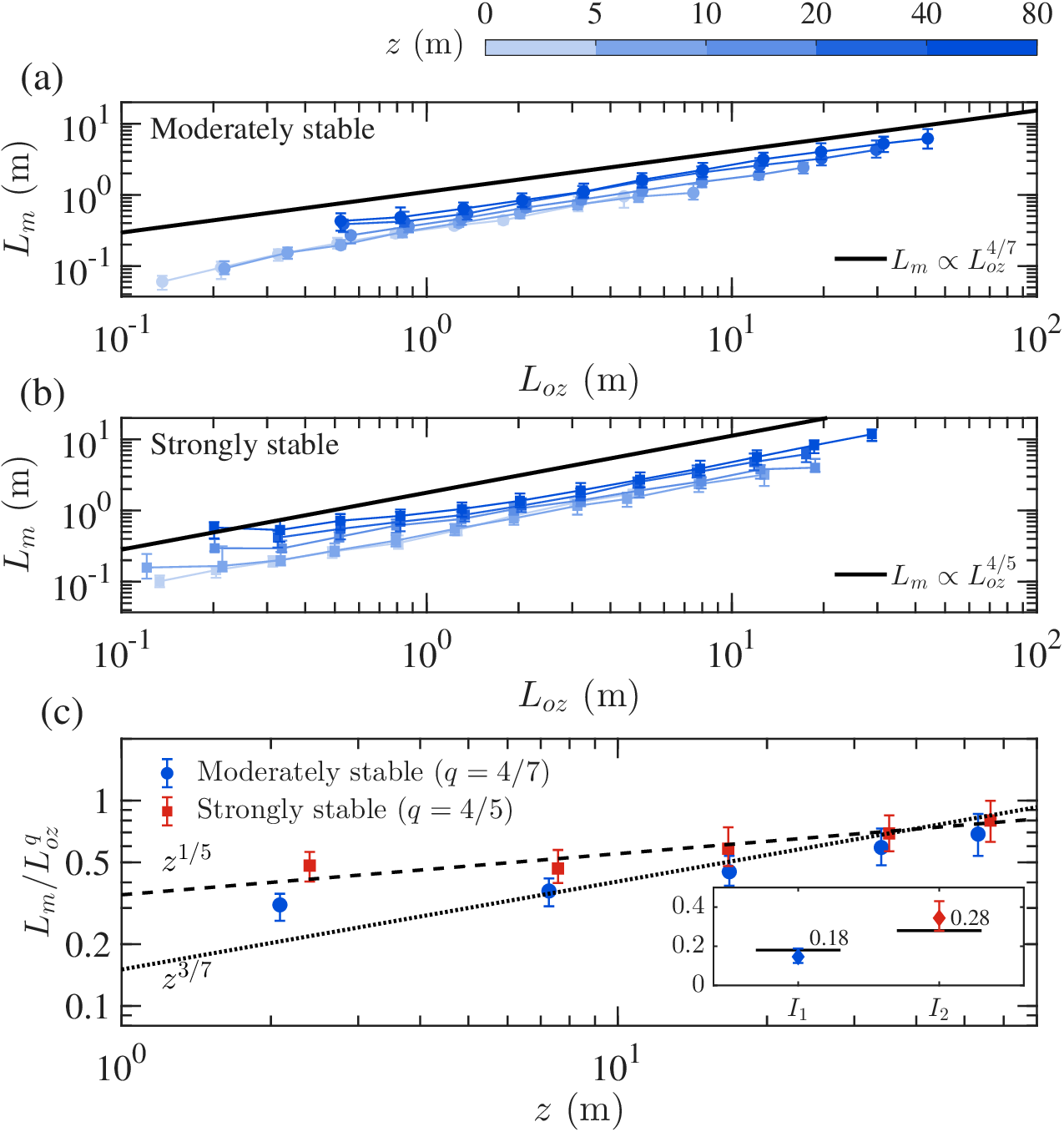}
\caption{(a--b) Relationships between $L_m$ and $L_{\mathrm{oz}}$ under moderately (a) and strongly (b) stable conditions, with colors indicating measurement height. The solid black lines indicate reference scalings of $L_m\sim L_{\mathrm{oz}}^{4/7}$ in (a) and $L_m\sim L_{\mathrm{oz}}^{4/5}$ in (b). (c) Height dependence of $L_m/L_{\mathrm{oz}}^{4/7}$ under moderately stable conditions (blue dots) and $L_m/L_{\mathrm{oz}}^{4/5}$ under strongly stable conditions (red squares). The dotted and dashed black lines indicate the $z^{3/7}$ and $z^{1/5}$ scalings, respectively. The inset compares the observed  $I_1$ and $I_2$ with their theoretical values of 0.18 and 0.28 shown by horizontal black lines. Symbols represent bin medians, and vertical bars indicate the corresponding upper and lower quartiles.\label{fig:1}}
\end{figure}

To test Eqs.~\eqref{eq:18} and \eqref{eq:20}, we first examine how $L_m$ varies with $L_{\mathrm{oz}}$ at different heights (Figs.~\ref{fig:1}a--b). The observations broadly follow the  $L_m\sim L_{\mathrm{oz}}^{4/7}$ and $L_m\sim L_{\mathrm{oz}}^{4/5}$ scalings under moderately and strongly stable conditions, respectively. Fitting the data gives 95\% confidence intervals of [0.55,~0.67] and [0.77,~0.85] for the exponent of $L_{\mathrm{oz}}$ under moderately and strongly stable conditions, respectively, which contain the predicted values of 4/7 $\approx$ 0.57 and 4/5 = 0.80. At a given ${L}_{\mathrm{oz}}$, however, ${L}_{m}$ increases with height, indicating an additional dependence on $z$. Eqs.~\eqref{eq:18} and \eqref{eq:20} predict this dependence as $L_m/L_{\mathrm{oz}}^{4/7}\sim z^{3/7}$ and $L_m/L_{\mathrm{oz}}^{4/5}\sim z^{1/5}$. Observations show that both ratios follow these scalings (Fig.~\ref{fig:1}c). Similarly, the 95\% confidence intervals for the exponent of $z$ are [0.18,~0.45] and [0.10,~0.24] under moderately and strongly stable conditions, respectively, which contain the predicted values of 3/7 $\approx$ 0.43 and 1/5 = 0.20. Furthermore, the theoretical values of $I_1$ and $I_2$ lie within the interquartile ranges of the values inferred from the observations (inset in Fig.~\ref{fig:1}c). These results support the predicted dependence of $L_m$ on $L_{\mathrm{oz}}$ and $z$.

\section{\label{sec:level3}Two-parameter mean velocity profile model}
To derive the functional form of the mean velocity profile from the relationship between ${L}_{m}$ and ${L}_{\mathrm{oz}}$, we consider moderately and strongly stable conditions separately. Under moderately stable conditions, substituting Eq.~\eqref{eq:18} into Eq.~\eqref{eq:8}, using the relations $\frac{g}{\overline{\theta }}\overline{{w}^{'}\theta '}=-\zeta {L}_{m}^{2}{S}^{3}/{\phi }_{m}$, ${N}^{2}=\mathrm{Ri}_{g}{S}^{2}$, and ${L}_{m}=\kappa z/{\phi }_{m}$ to replace $\frac{g}{\overline{\theta }}\overline{{w}^{'}\theta '}$, $N$, and ${L}_{m}$, respectively, and neglecting ${T}_{\mathrm{uvwp}}$, yield ${\phi }_{m}{\left( {\phi }_{m}-\zeta \right) }^{2}={A}_{1}^{2}\mathrm{Ri}_{g}^{3}$. However, the exact solution of this relation is too complicated to be practically useful. Given that $\mathrm{Ri}_{f}=\zeta /{\phi }_{m}\ll 1$ under moderately stable conditions, which indicates $\zeta \ll {\phi }_{m}$, we further approximate the equation as ${\left( {\phi }_{m}-\zeta \right) }^{3}={A}_{1}^{2}\mathrm{Ri}_{g}^{3}$, leading to the simplified solution:
\begin{equation}\label{eq:21}
{\phi }_{m}=\zeta +{A}_{1}^{2/3}\mathrm{Ri}_{g},
\end{equation}
where ${A}_{1}={I}_{1}^{-7/2}{\kappa }^{3/2}$. Under strongly stable conditions, the term ${T}_{\mathrm{uvwp}}$ in Eq.~\eqref{eq:8} becomes important and must be explicitly considered. According to Eq.~\eqref{eq:8}, the first-order variation of the transport term $\partial {T}_{\mathrm{uvwp}}$ dilates identically with that of the shear production term $\partial ({L}_{m}^{2}{S}^{3})$. Their ratio is therefore invariant under the dilation and is treated as a constant. Integrating from the transition between moderately and strongly stable conditions, where $T_{\mathrm{uvwp}}$ is negligible, yields
\begin{equation}\label{eq:22}
-\frac{\kappa z}{{u}_{*}^{3}}{T}_{\mathrm{uvwp}}={I}_{T}\left( {\phi }_{m}-{\phi }_{mc}\right) ,
\end{equation}
where ${I}_{T}$ is a coefficient, and ${\phi }_{mc}=\kappa {I}_{1}^{-1}{\left( {L}_{\mathrm{oz}}/z\right) }_{c}^{-4/7}$ is the critical ${\phi }_{m}$ at the transition from moderately to strongly stable conditions given by Eq.~\eqref{eq:18}. Substituting Eq.~\eqref{eq:20} and Eq.~\eqref{eq:22} into Eq.~\eqref{eq:8}, and again using the relations $\frac{g}{\overline{\theta }}\overline{{w}^{'}\theta '}=-\zeta {L}_{m}^{2}{S}^{3}/{\phi }_{m}$, ${N}^{2}=\mathrm{Ri}_{g}{S}^{2}$, and ${L}_{m}=\kappa z/{\phi }_{m}$ to replace $\frac{g}{\overline{\theta }}\overline{{w}^{'}\theta '}$, $N$, and ${L}_{m}$, respectively, yield ${I}_{T}\left( {\phi }_{m}-{\phi }_{mc}\right) ={A}_{2}\mathrm{Ri}_{g}^{3/2}{\phi }_{m}^{1/2}-{\phi }_{m}+\zeta$, where ${A}_{2}={I}_{2}^{-5/2}{\kappa }^{1/2}$. Solving this equation gives
\begin{equation}\label{eq:23}
{\phi }_{m}={\left( \frac{{A}_{2}\mathrm{Ri}_{g}^{3/2}+\sqrt{{A}_{2}^{2}\mathrm{Ri}_{g}^{3}+4\left( {I}_{T}{\phi }_{mc}+\zeta \right) \left( {I}_{T}+1\right) }}{2({I}_{T}+1)}\right) }^{2}.
\end{equation}
The coefficient ${I}_{T}$ is determined by requiring $\partial {\phi }_{m}/\partial \zeta$ to be continuous at the transition from moderately to strongly stable conditions, i.e., $\partial {\phi }_{m}/\partial \zeta {\left . \right| }_{\mathrm{Ri}_{g}\to \mathrm{Ri}_{gc}^{-}}=\partial {\phi }_{m}/\partial \zeta {\left . \right| }_{\mathrm{Ri}_{g}\to \mathrm{Ri}_{gc}^{+}}$, which gives ${I}_{T}={A}_{1}\mathrm{Ri}_{gc}^{3/2}{\phi }_{mc}^{-3/2}/2+{A}_{2}\mathrm{Ri}_{gc}^{3/2}{\phi }_{mc}^{-1/2}/2=0.75$.

\begin{figure}[t]
\centering
\includegraphics[width=0.9\columnwidth]{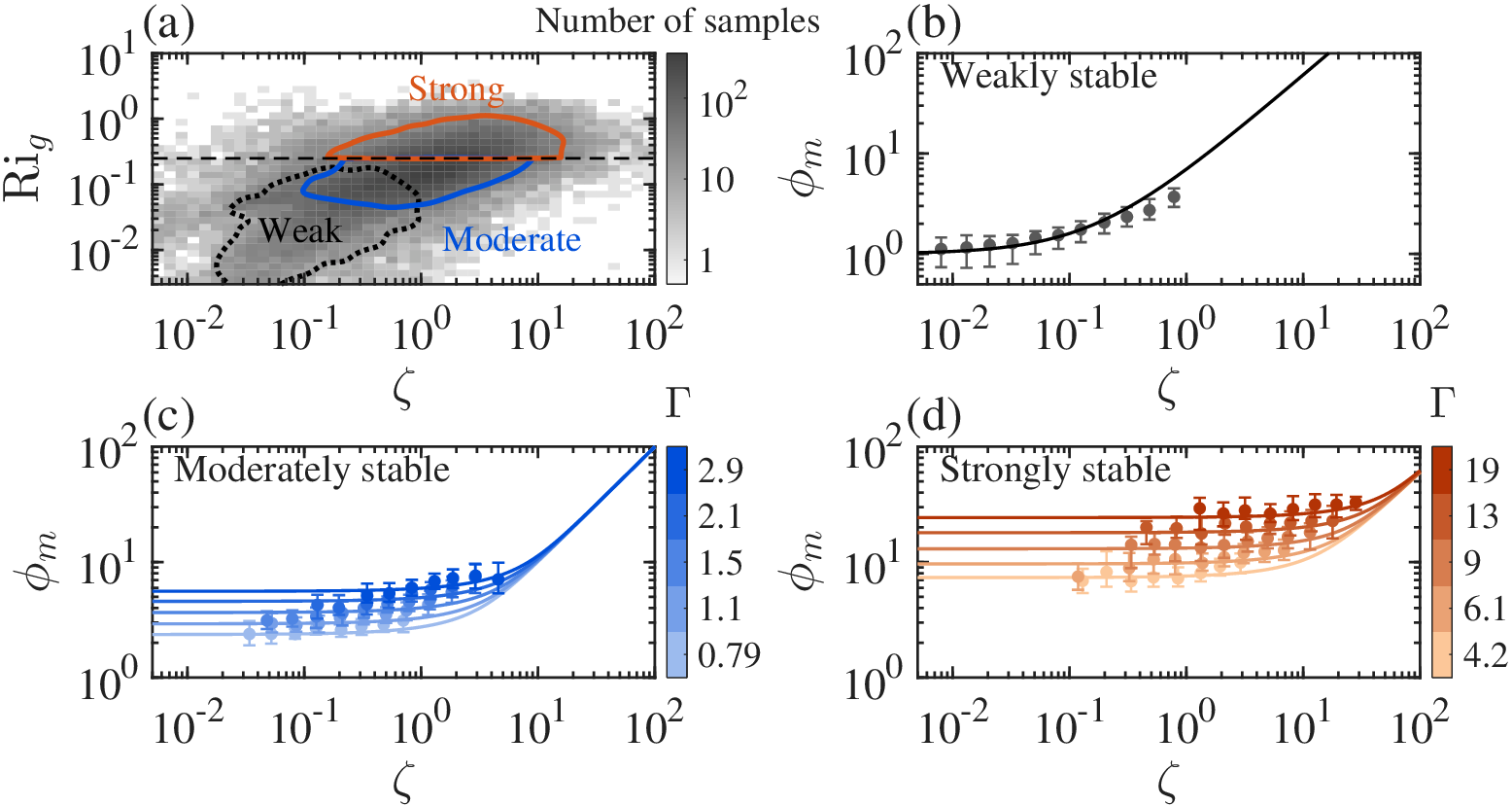}
\caption{(a) Distribution of samples in the $\zeta$--$\mathrm{Ri}_g$ plane. The black, blue, and red contours enclose 80\% of the samples in the weakly, moderately, and strongly stable regimes, respectively. (b) The relationship between $\phi_m$ and $\zeta$ under weakly stable conditions. The black curve represents Eq.~\eqref{eq:2}. (c--d) Dependence of $\phi_m$ on $\zeta$ for different $\Gamma$ under moderately (c) and strongly (d) stable conditions. Colored curves show the proposed theory. Symbols represent bin medians, and vertical bars indicate the corresponding upper and lower quartiles.
\label{fig:2}}
\end{figure}

Our theory expresses $\phi_m$ as a function of two parameters, $\zeta$ and $\mathrm{Ri}_g$. Figure~\ref{fig:2}a shows the parameter space spanned by $\zeta$ and $\mathrm{Ri}_g$ in the observations. The weakly, moderately, and strongly stable regimes overlap substantially in $\zeta$, and a given $\zeta$ corresponds to a wide range of $\mathrm{Ri}_g$, demonstrating that $\zeta$ alone does not uniquely distinguish different stable regimes. In the weakly stable regime, our theory reduces to Eq.~\eqref{eq:2}, so that $\phi_m$ depends on $\zeta$ alone, as confirmed by the observations in Fig.~\ref{fig:2}b. Under moderately and strongly stable conditions, however, testing the dependence of $\phi_m$ on $\mathrm{Ri}_g$ directly is affected by self-correlation, because both $\phi_m$ and $\mathrm{Ri}_g$ contain $S$. We therefore use an alternative parameter $\Gamma=\kappa zN/u_*=\mathrm{Ri}_g^{1/2}\phi_m$, which does not contain $S$. Substituting $\mathrm{Ri}_g=\Gamma^2/\phi_m^2$ into Eqs.~\eqref{eq:21} and \eqref{eq:23} and solving them numerically gives $\phi_m$ as a function of $\zeta$ and $\Gamma$, so that $S$ enters only the observed $\phi_m$. Figures~\ref{fig:2}c--d show the relationship between $\phi_m$ and $\zeta$ in different $\Gamma$ bins under moderately and strongly stable conditions, respectively, together with Eqs.~\eqref{eq:21} and \eqref{eq:23} calculated using the median $\Gamma$ of each bin (colored curves). At a given $\zeta$, $\phi_m$ separates systematically with $\Gamma$, confirming that a second parameter is needed in addition to $\zeta$. Our theory reproduces this separation and the observed dependence of $\phi_m$ on both $\zeta$ and $\Gamma$. To test whether any systematic error remains, Fig. S1a shows the ratio $\phi_m/\phi_{m,\mathrm{theory}}$ as a function of $\zeta$ and $\Gamma$, where $\phi_{m,\mathrm{theory}}$ is given by our theory. The ratio shows no systematic variation with either parameter, as its correlation coefficients with $\zeta$ and $\Gamma$ are within $\pm0.05$. Since $\phi_m$, $\zeta$, and $\Gamma$ still share $u_*$, we further performed a Monte Carlo surrogate-data test~\cite{Theiler1992} to examine the influence of the self-correlation. The results show that the agreement between the observations and the theory is not an artifact of the shared $u_*$ (see Text~S4 and Fig. S1 in the Supplemental Material~\cite{SupplementalMaterial}).

Our results help explain why the coefficient $\beta$ in the linear expansion of $\phi_m$ (Eq.~\eqref{eq:2}) has been reported to range from 4.7 to 9.4 across different datasets \cite{Foken2006,Hogstrom1988}. The reason is that $\zeta$ ranges of the moderately and strongly stable regimes overlap with that of the weakly stable regime, and a given $\zeta$ corresponds to a range of ${\phi }_{m}$ rather than a single value. Consequently, the $\beta$ obtained by fitting Eq.~\eqref{eq:2} depends on the relative contributions of these regimes, which vary among datasets. To illustrate this dependence, Fig.~S2 in the Supplemental Material \cite{SupplementalMaterial} shows the fitted $\beta$ for different proportions of moderately and strongly stable samples. Increasing the proportion of moderately stable samples produces a modest increase in $\beta$, whereas increasing the proportion of strongly stable samples leads to a much larger increase. When both regimes are included, the fitted values span the reported range, supporting differences in regime composition as a contributor to the variability in empirical estimates of $\beta$.

\begin{figure}[t]
\centering
\includegraphics[width=0.8\columnwidth]{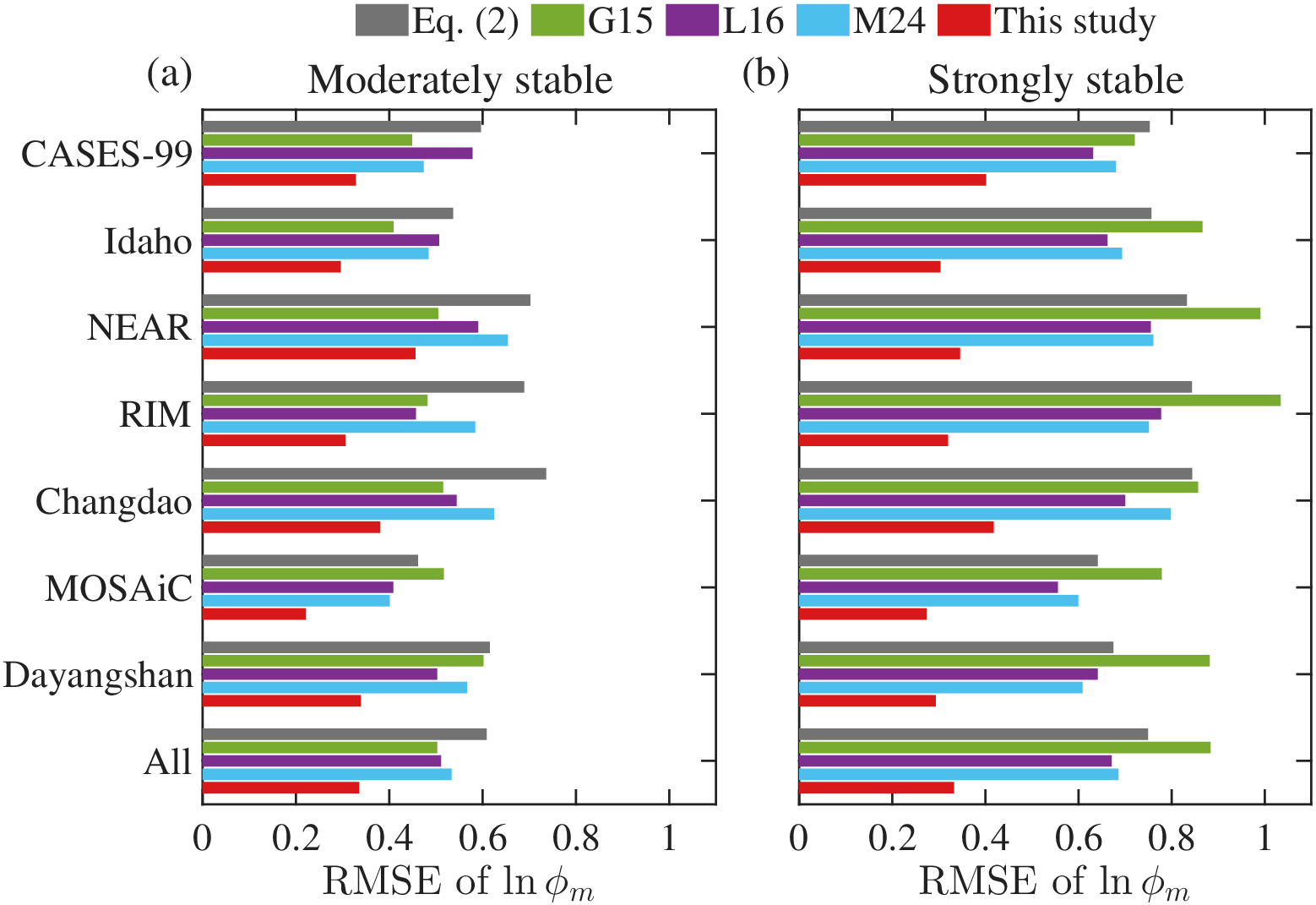}
\caption{The RMSE of $\ln\phi_m$ for Eq. (2) (grey),  G15 \cite{Grachev2015} (green), L16 \cite{Li2016} (purple), M24 \cite{Mosso2024} (blue), and the proposed theory (red) under (a) moderately and (b) strongly stable conditions over the datasets used in this study.\label{fig:3}}
\end{figure}

Figure~\ref{fig:3} compares our theory with Eq.~\eqref{eq:2} and three existing models: that of Grachev et al.~\cite{Grachev2015} (G15), which expresses $\phi_m$ in terms of $L_{\mathrm{oz}}$ through dimensional analysis; that of Li et al.~\cite{Li2016} (L16), which introduces $L_{oz}$ into the phenomenological model of Katul et al.~\cite{Katul2011}; and that of Mosso et al.~\cite{Mosso2024} (M24), which extends the approach of Stiperski and Calaf~\cite{Stiperski2023} to express $\phi_m$ as a function of both $\zeta$ and the turbulence anisotropy. Model performance is evaluated using the root-mean-square error (RMSE) of $\ln\phi_m$. This logarithmic measure is used because $\phi_m$ spans more than two orders of magnitude, making the RMSE in linear space sensitive to large $\phi_m$. The proposed theory yields the lowest RMSE for every dataset under both moderately and strongly stable conditions. For all datasets together, it reduces the RMSE by 45\%, 33\%, 34\%, and 37\% relative to Eq.~\eqref{eq:2}, G15, L16, and M24, respectively, under moderately stable conditions, and by 56\%, 62\%, 51\%, and 52\% under strongly stable conditions. Despite incorporating a second parameter, M24 reduces the RMSE relative to Eq.~\eqref{eq:2} by only 12\% and 8\% under moderately and strongly stable conditions, respectively. This limited improvement is likely because of the predominantly anisotropic turbulence in these regimes, where the anisotropy parameter remains near its strongly anisotropic limit and varies little, leaving $\phi_m$ effectively a function of $\zeta$ alone.

\section{\label{sec:level4}Conclusions and discussion}
In summary, Lie group analysis shows that the mixing length in stable boundary layers is constrained by the Ozmidov scale through two distinct scaling laws, with exponents of 4/7 at moderate stability and 4/5 at strong stability, corresponding to vertically coupled eddies and vertically decoupled thin layers, respectively. These scalings yield a two-parameter mean velocity profile model that depends on $\zeta$ and $\mathrm{Ri}_g$, with no coefficients fitted to the observations. This two-parameter model extends MOST to the stability regimes beyond weak stability and can be readily incorporated into turbulence parameterizations. The present analysis assumes stationarity, whereas submeso motions and synoptic variability can also affect momentum transport in stable boundary layers \cite{Mahrt2020,Qin2025}. Future work will extend this framework to nonstationary conditions and other stably stratified wall-bounded flows.

\begin{acknowledgments}
X. S. acknowledges support from the
National Natural Science Foundation of China (Grant No. 423B2502). N. Z. acknowledges support from the National Natural Science Foundation of China (Grant Nos. 42275065 and U2342221) and key innovation team of China Meteorological Administration (CMA2022ZD09). 
\end{acknowledgments}


\bibliography{references}
\end{document}


\title{Supplemental Material: A Two-parameter Mean Velocity Profile in Stably Stratified Atmospheric Boundary Layers Based on Lie Group Analysis}
\author{Xin Shao}
\altaffiliation{Present address: Department of Earth and Environment, Boston University, Boston, MA 02215, USA.}
\affiliation{State Key Laboratory of Severe Weather Meteorological Science and Technology, Nanjing University, Nanjing, 210023, China}
\affiliation{Key Laboratory of Urban Meteorology, China Meteorological Administration, Beijing, 100089, China}
\affiliation{School of Atmospheric Sciences, Nanjing University, Nanjing, 210023, China}
\author{Ning Zhang}
\email{ningzhang@nju.edu.cn}
\affiliation{State Key Laboratory of Severe Weather Meteorological Science and Technology, Nanjing University, Nanjing, 210023, China}
\affiliation{Key Laboratory of Urban Meteorology, China Meteorological Administration, Beijing, 100089, China}
\affiliation{School of Atmospheric Sciences, Nanjing University, Nanjing, 210023, China}
\author{Jianning Sun}
\affiliation{School of Atmospheric Sciences, Nanjing University, Nanjing, 210023, China}
\affiliation{Joint International Research Laboratory of Atmospheric and Earth System Sciences, Nanjing University, Nanjing, 210023, China}
\author{Chaoxun Hang}
\affiliation{School of Oceanography, Shanghai Jiao Tong University, Shanghai, 200030, China}
\author{Changwei Liu}
\affiliation{School of Atmospheric Sciences, Sun Yat-sen University, and Southern Marine Science and Engineering Guangdong Laboratory (Zhuhai), Zhuhai, China}
\maketitle

\section*{S1. Details of the data and data processing}

This study uses seven observational datasets, including CASES-99 (the Cooperative Atmosphere-Surface Exchange Study in October 1999)  \cite{Poulos2002}, Idaho experiment \cite{Gao2024}, NEAR and RIM towers from METCRAX-II (the second Meteor Crater Experiment) \cite{Jeglum2016}, Changdao experiment, MOSAiC (Multidisciplinary drifting Observatory for the Study of Arctic Climate) \cite{Liu2023}, and Dayangshan experiment. Details of the datasets:

\noindent(1) The CASES-99 dataset contains ultrasonic turbulence measurement with a sampling frequency of 20 Hz on a 60-m tower over flat terrain in southeast Kansas. Sonic anemometers were installed at 1.5, 5, 10, 20, 30, 40, 50, and 55 m.

\noindent(2) The Idaho experimental site is located on the western edge of the Eastern Snake River Plain. The experimental site is surrounded by rolling grasslands and sagebrush. There were a 10-m tower and a 62-m tower at the experimental site separated by about 10 m. Twelve three-dimensional sonic anemometers with a sampling frequency of 10 Hz were installed on the towers at height levels of 1.2, 2.0, 3.5, 6.0, 8.2, 12.8, 15.8, 23.0, 30.3, 40.2, 50.6, and 60.5 m. The 10-m tower hosts the bottom four levels and the 62-m tower hosts the top eight levels.

\noindent(3) The METCRAX-II field campaign was conducted around the Barringer Meteorite Crater near Winslow, Arizona. Data collected from the NEAR tower and the RIM tower are used in this study. Sonic anemometers with a sampling frequency of 20 Hz were installed at 3, 10, 15, 20, 25, 30, 35, 40, 45, 50 m on the NEAR tower and at 5, 10, 15, 20, 25, 30, 35, 40 m on the RIM tower.

\noindent(4) The Changdao experiment was conducted from February to June 2024 at the Changdao National Climate Observatory (37.933°N, 120.733°E, 39.7 m above mean sea level), located on Nanchangshan Island, Yantai, Shandong Province, China. The island, about 7 km long and 4 km wide, lies between the Bohai Sea and the Yellow Sea and is dominated by low hills (up to 156 m) running north--south, with the terrain rising from west to east. The observatory is located on the western side of the island, and the tower is surrounded by grass and shrubs. Four three-dimensional sonic anemometers (CSAT3BH, Campbell Scientific) were mounted on a tower at 2, 8, 18, and 50 m above ground level and sampled the three wind components and sonic temperature at 20 Hz.

\noindent(5) The MOSAiC dataset was collected from a meteorological tower of 10-m height. The tower is located over the Arctic sea-ice surface. Three sonic anemometers with a sampling frequency of 10 Hz were installed on the tower at height levels of 2, 6, and 10 m.

\noindent(6) The Dayangshan observation station is located at the southwestern tip of Dashantang Island in Zhoushan, Zhejiang province, China (30.592°N, 122.021°E). The station features a 105-m-tall meteorological tower situated near the shoreline, with three sonic anemometers installed at height levels of 40, 60, and 80 m. The sampling frequency is 10 Hz. The data used in this study were collected from September 2022 to November 2023. The surrounding land surface consists predominantly of exposed rock and bare soil and gravel, with limited vegetation cover.  

The data are split into 15-min segments for the turbulence variables calculation. A double coordinate rotation was applied to align the mean wind direction with the mean streamwise direction and set the mean vertical velocity to zero. Within each segment, nonstationary trends were removed by fitting and subtracting a second-order polynomial. The mean velocity gradient $S=\partial U/\partial z$ and temperature gradient $\partial\overline{\theta}/\partial z$, where $\theta$ denotes the potential temperature, are computed by fitting polynomial functions to the mean wind speed and the mean potential temperature profiles. The turbulence dissipation rate $\varepsilon$ is obtained by fitting the relation ${S}_{2}\left( r\right) =2.13{\varepsilon }^{2/3}{r}^{2/3}$ \cite{Stull1988}, where ${S}_{2}\left( r\right) =\overline{{\left( u\left( t+r/U\right) -u\left( t\right) \right) }^{2}}$ with $t$ denoting the time and $r$ denoting the separation scale following Taylor's frozen eddy hypothesis. The buoyancy frequency is computed as $N=\left(\frac{g}{\overline{\theta}}\frac{\partial\overline{\theta}}{\partial z}\right)^{1/2}$, where $g$ is the gravitational acceleration, and the gradient Richardson number is computed as $\mathrm{Ri}_g=N^2/S^2$. The friction velocity is computed as $u_*=\left(-\overline{u'w'}\right)^{1/2}$, and the stability parameter is computed as as $\zeta=-\kappa zg\overline{w'\theta'}/\left(\overline{\theta}u_*^3\right)$. The Ozmidov length scale is computed as $L_{\mathrm{oz}}=(\varepsilon/N^3)^{1/2}$. Segments with $L_{\mathrm{oz}}<0.1$~m were excluded, because the acoustic path length of the sonic anemometers is about 0.1~m, which limits the smallest resolvable eddies. 

\section*{S2. Lie group analysis on differential equations}

Denote Eqs.~(6)--(8) collectively as
\begin{equation}\label{eq:S1}
M\left( X\right) =0,
\end{equation}
where $X=({P}_{x},\partial z,{L}_{m},S,\overline{\theta },\overline{{w}^{'}{\theta }^{'}},{L}_{\mathrm{oz}},{T}_{\mathrm{uvwp}})$ denotes the set of variables appearing in Eqs.~(6)--(8). Note that the radiative heating/cooling rate $J$  acts as a background forcing and does not dilate with the flow variables. The Lie group method seeks a one-parameter Lie group of transformations
\begin{equation}\label{eq:S2}
\widetilde{X}=X(\epsilon ),
\end{equation}
that leaves the form of $M$ invariant, namely
\begin{equation}\label{eq:S3}
M\left( \widetilde{X}\right) =0,
\end{equation}
where the tilde indicates the transformed variables and $\epsilon$ is the group parameter. The value $\epsilon =0$ corresponds to the identity transformation, i.e., $\widetilde{X}=X$. For sufficiently small $\epsilon$, Eq.~\eqref{eq:S2} can be expanded using a Taylor series as:
\begin{equation}\label{eq:S4}
\widetilde{X}=X+\vec{\xi }(X)\epsilon +O({\epsilon }^{2}),
\end{equation}
where $\vec{\xi }$ is the so-called infinitesimal generator of the transformation, expressed as
\begin{equation}\label{eq:S5}
\begin{aligned}
\vec{\xi }={\xi }_{P}\frac{\partial }{\partial {P}_{x}}+{\xi }_{z}\frac{\partial }{\partial (\partial z)}+{\xi }_{m}\frac{\partial }{\partial {L}_{m}}+{\xi }_{S}\frac{\partial }{\partial S}\\+{\xi }_{\theta }\frac{\partial }{\partial \overline{\theta }}+{\xi }_{w\theta }\frac{\partial }{\partial \overline{{w}^{'}{\theta }^{'}}}&+{\xi }_{\mathrm{oz}}\frac{\partial }{\partial {L}_{\mathrm{oz}}}+{\xi }_{T}\frac{\partial }{\partial {T}_{\mathrm{uvwp}}}+{\vec{\xi }}_{\mathrm{pr}},
\end{aligned}
\end{equation}
where ${\xi }_{P}$, ${\xi }_{z}$, ${\xi }_{m}$, ${\xi }_{S}$, ${\xi }_{\theta }$, ${\xi }_{w\theta }$, ${\xi }_{\mathrm{oz}}$, and ${\xi }_{T}$ are infinitesimal coefficients, and ${\vec{\xi }}_{\mathrm{pr}}$ is the prolongation that extends the action of the transformation to derivatives of the variables. Substituting Eq.~\eqref{eq:S4} into Eq.~\eqref{eq:S3}, applying a Taylor expansion, and ignoring high order terms of $\epsilon$ yield
\begin{equation}\label{eq:S6}
\begin{aligned}
{\xi }_{P}\frac{\partial M}{\partial {P}_{x}}+{\xi }_{z}\frac{\partial M}{\partial (\partial z)}&+{\xi }_{m}\frac{\partial M}{\partial {L}_{m}}+{\xi }_{S}\frac{\partial M}{\partial S}\\&+{\xi }_{\theta }\frac{\partial M}{\partial \overline{\theta }}+{\xi }_{w\theta }\frac{\partial M}{\partial \overline{{w}^{'}{\theta }^{'}}}+{\xi }_{\mathrm{oz}}\frac{\partial M}{\partial {L}_{\mathrm{oz}}}+{\xi }_{T}\frac{\partial M}{\partial {T}_{\mathrm{uvwp}}}+{\vec{\xi }}_{\mathrm{pr}}(M)=0.
\end{aligned}
\end{equation}
The infinitesimal coefficients can be obtained by solving Eq.~\eqref{eq:S6}. However, the derivation is lengthy and is therefore omitted here. Detailed derivation can be found in Cantwell \cite{Cantwell2002} and Hassani \cite{Hassani2013}. The resulting infinitesimal coefficients take the form
\begin{equation}
\label{eq:S7}
\begin{aligned}{\xi }_{P}={b}_{P}{P}_{x},{\xi }_{z}={b}_{z}\partial z,&{\xi }_{m}={b}_{m}{L}_{m}, {\xi }_{S}={b}_{S}S,\\&{\xi }_{\theta }={b}_{\theta }\overline{\theta }, {\xi }_{w\theta }={b}_{w\theta }\overline{{w}^{'}{\theta }^{'}},{\xi }_{\mathrm{oz}}={b}_{\mathrm{oz}}{L}_{\mathrm{oz}},{\xi }_{T}={b}_{T}{T}_{\mathrm{uvwp}},
\end{aligned}
\end{equation}
where ${b}_{P}$, ${b}_{z}$, ${b}_{m}$, ${b}_{S}$, ${b}_{\theta }$, ${b}_{w\theta }$, ${b}_{\mathrm{oz}}$, and ${b}_{T}$ are group parameters. Eq.~\eqref{eq:S4} indicates that
\begin{equation}\label{eq:S8}
\begin{aligned}
d\epsilon =\frac{d{P}_{x}}{{\xi }_{P}}=\frac{d(\partial z)}{{\xi }_{z}}=\frac{d{L}_{m}}{{\xi }_{m}}=\frac{dS}{{\xi }_{S}}=\frac{d\overline{\theta }}{{\xi }_{\theta }}=\frac{d\overline{{w}^{'}{\theta }^{'}}}{{\xi }_{w\theta }}=\frac{d{L}_{\mathrm{oz}}}{{\xi }_{\mathrm{oz}}}=\frac{d{T}_{\mathrm{uvwp}}}{{\xi}_{T}}.
\end{aligned}
\end{equation}
Eq.~\eqref{eq:S8} is known as characteristic equation. Integrating Eq.~\eqref{eq:S8} yields the transformations of the variables as:
\begin{equation}\label{eq:S9}
\begin{aligned}
&\widetilde{{P}_{x}}={e}^{{b}_{P}\epsilon }{P}_{x},\widetilde{\partial z}={e}^{{b}_{z}\epsilon }\partial z,\widetilde{{L}_{m}}={e}^{{b}_{m}\epsilon }{L}_{m},\widetilde{S}={e}^{{b}_{S}\epsilon }S,\widetilde{\overline{\theta }}={e}^{{b}_{\theta }\epsilon }\overline{\theta },\\&\widetilde{\overline{{w}^{'}{\theta }^{'}}}={e}^{{b}_{w\theta }\epsilon }\overline{{w}^{'}{\theta }^{'}},\widetilde{{L}_{\mathrm{oz}}}={e}^{{b}_{\mathrm{oz}}\epsilon }{L}_{\mathrm{oz}},\widetilde{{T}_{\mathrm{uvwp}}}={e}^{{b}_{T}\epsilon }{T}_{\mathrm{uvwp}}.
\end{aligned}
\end{equation}
For notational simplicity, $\epsilon$ is absorbed into ${b}_{P}$, ${b}_{z}$, ${b}_{m}$, ${b}_{S}$, ${b}_{\theta }$, ${b}_{w\theta }$, ${b}_{\mathrm{oz}}$, and ${b}_{T}$. Eq.~\eqref{eq:S9} can then be rewritten as
\begin{equation}\label{eq:S10}
\begin{aligned}
&\widetilde{{P}_{x}}={e}^{{a}_{P}}{P}_{x},\widetilde{\partial z}={e}^{{a}_{z}}\partial z,\widetilde{{L}_{m}}={e}^{{a}_{m}}{L}_{m},\widetilde{S}={e}^{{a}_{S}}S, \widetilde{\overline{\theta }}={e}^{{a}_{\theta }}\overline{\theta },\\&\widetilde{\overline{{w}^{'}{\theta }^{'}}}={e}^{{a}_{w\theta }}\overline{{w}^{'}{\theta }^{'}},\widetilde{{L}_{\mathrm{oz}}}={e}^{{a}_{\mathrm{oz}}}{L}_{\mathrm{oz}},\widetilde{{T}_{\mathrm{uvwp}}}={e}^{{a}_{T}}{T}_{\mathrm{uvwp}}.
\end{aligned}
\end{equation}
where ${a}_{P}={b}_{P}\epsilon$, ${a}_{z}={b}_{z}\epsilon$, ${a}_{m}={b}_{m}\epsilon$, ${a}_{S}={b}_{S}\epsilon$, ${a}_{\theta }={b}_{\theta }\epsilon$, ${a}_{w\theta }={b}_{w\theta }\epsilon$, ${a}_{\mathrm{oz}}={b}_{\mathrm{oz}}\epsilon$, and ${a}_{T}={b}_{T}\epsilon$. The transformations in Eq.~\eqref{eq:S10} are dilation transformations, as they rescale each variable multiplicatively by an exponential factor while preserving the form of the governing equations.


\section*{S3. The relationship between $L_m$ and $L_{oz}$ based on MOST}

With  ${T}_{\mathrm{uvwp}}$ neglected, Eq.~(8) can be rewritten as
\begin{equation}\label{eq:S12}
\frac{{L}_{\mathrm{oz}}}{z}=\sqrt{\frac{{L}_{m}^{2}}{{z}^{2}}\frac{(1-\mathrm{Ri}_{f})}{\mathrm{Ri}_{g}^{3/2}}}.
\end{equation}
To further express this relationship within the MOST framework, we use the relations $\mathrm{Ri}_{f}=\zeta /{\phi }_{m}$ and $\mathrm{Ri}_{g}=\zeta {\phi }_{h}/{\phi }_{m}^{2}$ to replace $\mathrm{Ri}_{f}$ and $\mathrm{Ri}_{g}$ in Eq.~\eqref{eq:S12}, respectively, where ${\phi }_{h}=\frac{\kappa z}{{\theta }_{*}}\frac{\partial \overline{\theta }}{\partial z}$ and ${\theta }_{*}=-\overline{{w}^{'}{\theta }^{'}}/{u}_{*}$. Previous studies give that  ${\phi }_{m}={\phi }_{h}=1+6\zeta$ \cite{Businger1971,Dyer1974,Hogstrom1988,Monin1954}, which leads to ${\phi }_{m}={\phi }_{h}=\kappa z/{L}_{m}$ and $\zeta =0.17(\kappa z/{L}_{m}-1)$. Substituting these expressions into Eq.~\eqref{eq:S12} yields
\begin{equation}\label{eq:S13}
\frac{{L}_{\mathrm{oz}}}{z}=\frac{{L}_{m}}{z}\sqrt{\frac{{\kappa }^{3/2}-0.17{\kappa }^{1/2}\left( \kappa -L_{m}/z\right) }{{\left( 0.17\kappa -0.17L_{m}/z\right) }^{3/2}}}.
\end{equation}

\section*{S4. Monte Carlo surrogate-data test}

\begin{figure}[!htbp]
\centering
\includegraphics[width=0.75\columnwidth]{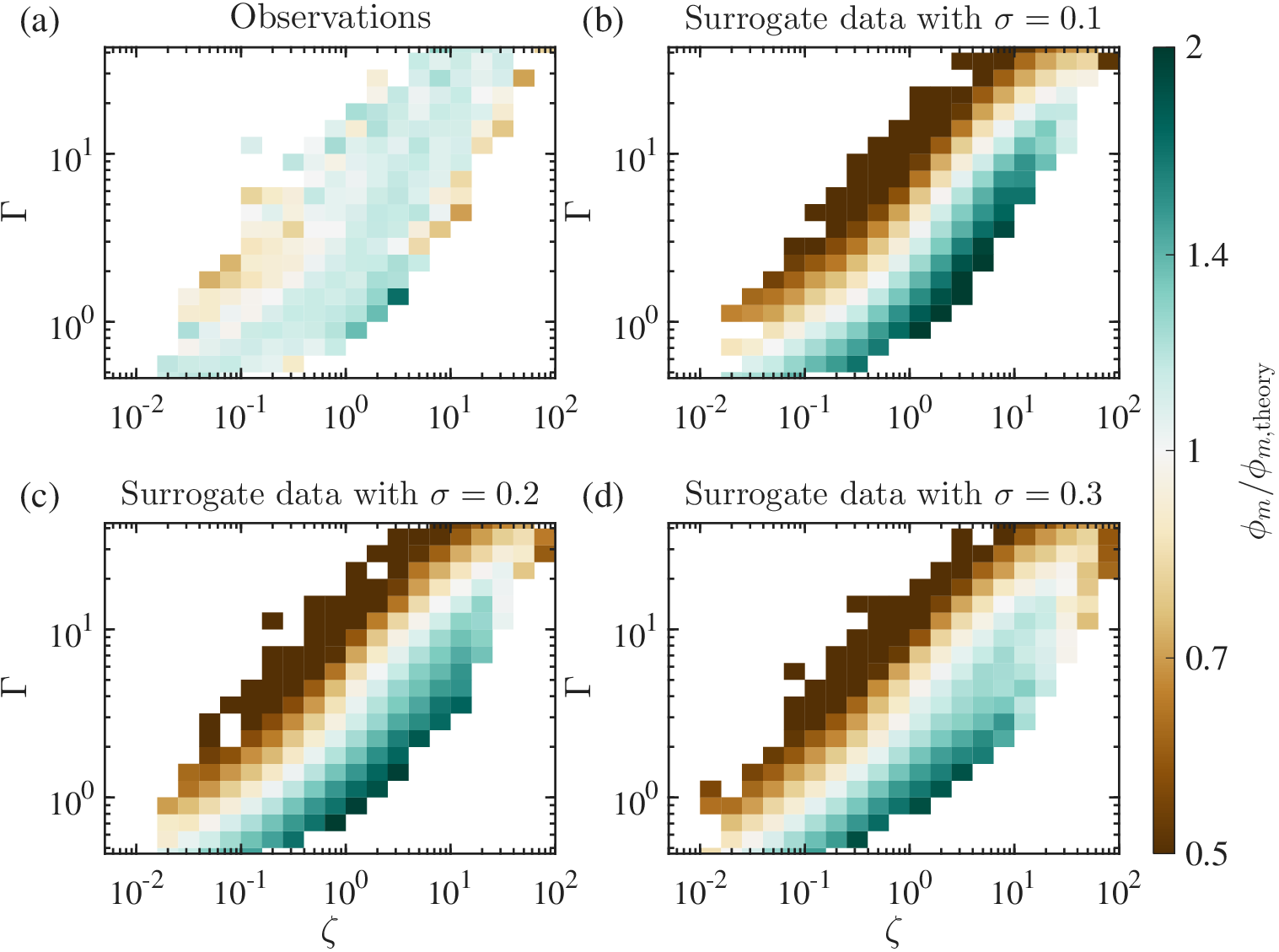}
\caption{Ratio $\phi_m/\phi_{m,\mathrm{theory}}$ across the $\zeta$--$\Gamma$ plane of (a) the observations and (b--d) the surrogate data with (b) $\sigma=0.1$, (c) $\sigma=0.2$, (d) $\sigma=0.3$, where $\phi_{m,\mathrm{theory}}$ is given by our theory.}
\label{fig:S1}
\end{figure}

The observed $\phi_m$, $\zeta$, and $\Gamma$ all contain the friction velocity $u_*$. To assess the influence of this shared variable, we perform a Monte Carlo surrogate-data test~\cite{Theiler1992}. The surrogate data are constructed under the null hypothesis that $\phi_m$ depends on $\zeta$ alone, so that any dependence on $\Gamma$ arises only from the shared $u_*$. For each observed sample, we set $\phi_m=\phi_0(\zeta)$, where $\phi_0$ is the median of the observed $\phi_m$ of the moderately and strongly stable samples in 0.1-decade bins of $\zeta$, and then impose a random error on $u_*$, i.e., $u_*\rightarrow u_*e^{\delta}$, where $\delta$ is normally distributed with zero mean and standard deviation $\sigma$. Accordingly, $\phi_m$ and $\Gamma$ are multiplied by $e^{-\delta}$ and $\zeta$ by $e^{-3\delta}$. We use $\sigma=0.1$, 0.2, and 0.3, corresponding to errors in $u_*$ of about 10--30\%. The surrogate data are then analyzed exactly as the observations. If the agreement of the theory and observations in Fig.~2 of the main text were produced by the shared $u_*$, the ratios $\phi_m/\phi_{m,\mathrm{theory}}$ of the surrogate data would, like those of the observations, show no systematic variation with $\zeta$ and $\Gamma$. In contrast, if the ratios $\phi_m/\phi_{m,\mathrm{theory}}$ of the surrogate data vary systematically with $\zeta$ and $\Gamma$, while those of the observations do not, the shared $u_*$ alone cannot produce the agreement, and the agreement then reflects a real dependence of $\phi_m$ on $\Gamma$, as described by the theory. Fig.~\ref{fig:S1} shows the results. In the observations, $\phi_m/\phi_{m,\mathrm{theory}}$ shows no systematic variation with either $\zeta$ or $\Gamma$ (Fig.~\ref{fig:S1}a). In the surrogate data, by contrast, it falls well below unity at small $\zeta$ and large $\Gamma$ and exceeds unity at large $\zeta$ and small $\Gamma$ (Fig.~\ref{fig:S1}b--d). The observed agreement therefore reflects a real dependence of $\phi_m$ on $\Gamma$, rather than an artifact of the shared $u_*$.

\begin{figure}[!htbp]
\centering
\includegraphics[width=0.7\columnwidth]{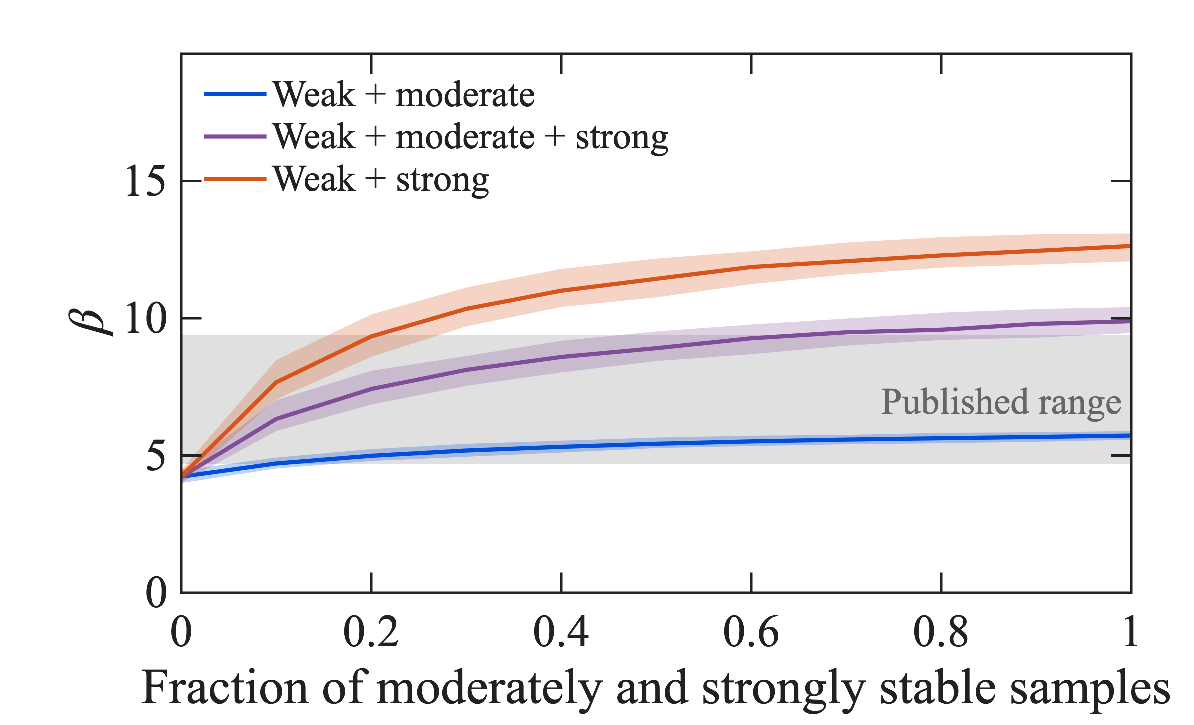}
\caption{The coefficient $\beta$ in Eq. (2) obtained by fitting $\phi_m=1+\beta\zeta$ to subsets of the data with $0<\zeta<1$ that contain different fractions of moderately and strongly stable samples. Each subset consists of 2000 samples drawn at random. For each fraction, the random selection is repeated 200 times. Lines and shading show the median and the 95\% range of $\beta$, where blue indicates mixing weakly stable samples with moderately stable samples, red indicates mixing weakly stable samples with strongly stable samples, and purple indicates mixing weakly stable samples with equal numbers of both moderately and strongly stable samples. The grey band denotes the range of $\beta$ reported in the literature (4.7--9.4).}
\label{fig:S2}
\end{figure}

\clearpage

\bibliography{references}